\documentclass[acmsmall,screen]{acmart}

\acmJournal{PACMHCI}

\usepackage{tabularx}
\AtBeginDocument{%
  }

\setcopyright{acmlicensed}
\copyrightyear{2027}
\acmYear{2027}
\acmDOI{XXXXXXX.XXXXXXX}

\begin{document}

\title[What Counts as Evidence of Student Judgment]{What Counts as Evidence of Student Judgment? A Four-Year Longitudinal Study of Instructor--Student Governance and Accountability in AI-Assisted Coursework}

% \author{Author Name}
% \affiliation{%
%   \institution{Institution Name}
%   \city{City}
%   \country{Country}}
% \email{author@example.com}

% \author{Anonymous Author(s)}

% 1. Yibo Meng
\author{Yibo Meng}
\email{yim4007@med.cornell.edu}
\affiliation{%
  \institution{Cornell University}
  \city{Ithaca}
  \state{NY}
  \country{USA}
}

% 2. Jinyuan Zhan
\author{Jinyuan Zhan}
\email{e1144086@u.nus.edu}
\affiliation{%
  \institution{National University of Singapore}
  \city{Singapore}
  \country{Singapore}
}

% 3. Ruiqi Chen
\author{Ruiqi Chen}
\email{ruiqich@uw.edu}
\affiliation{%
  \institution{University of Michigan}
  \city{Ann Arbor}
  \state{MI}
  \country{USA}
}

% 4. Yancheng Zhang
\author{Yancheng Zhang}
\email{Yancheng.Zhang.DPHIL@said.oxford.edu}
\affiliation{%
  \institution{University of Oxford Sa\"{\i}d Business School}
  \streetaddress{Park End Street}
  \city{Oxford}
  \country{United Kingdom}
}

% 5. Peilin Yang
\author{Peilin Yang}
\email{Peilin.Yang.DPHIL@said.oxford.edu}
\affiliation{%
  \institution{University of Oxford Sa\"{\i}d Business School}
  \streetaddress{Park End Street}
  \city{Oxford}
  \country{United Kingdom}
}

% 6. Huidi Lu
\author{Huidi Lu}
\orcid{0000-0001-9719-0979}
\email{huidi.lu@sbs.ox.ac.uk}
\affiliation{%
  \institution{University of Oxford Sa\"{\i}d Business School}
  \streetaddress{Park End Street}
  \city{Oxford}
  \postcode{OX1 1HP}
  \country{United Kingdom}
}

% 7. Hongkai Chen (Corresponding Author)
\author{Hongkai Chen}
\authornote{Corresponding author.}
\orcid{0000-0001-7206-6584}
\email{hkchen@ie.cuhk.edu.hk}
\affiliation{
  \institution{The Chinese University of Hong Kong}
  \city{Hong Kong}
  \country{Hong Kong}
}

\begin{abstract}
University coursework relies on ongoing, asymmetric coordination between instructors and students, mediated by course policies, disclosure statements, and process records that sustain mutual accountability and support evidence for learning.
When students incorporate generative AI (GenAI) into coursework, little is known about whether these governance arrangements remain workable as student AI practices evolve over time.
We conducted a four-year longitudinal interview study with 21 university faculty members in mainland China across four annual waves (October 2023--2026), with 18 completing all four waves.
Among the 18 complete cases, 12 followed a recurring trajectory from initial resistance to selective accommodation and then renewed concern; three supported GenAI early before converging on similar concerns, two maintained consistent restrictions, and one consistently dismissed AI's disciplinary relevance.
During accommodation, differentiated permissions, disclosures, and process documentation helped instructors coordinate acceptable assistance and make AI participation manageable.
By Wave~4, however, instructors observed students orchestrating multiple AI models to generate, cross-check, grade, and revise coursework---producing accurate, rule-compliant submissions that obscured whether students had exercised independent academic training.
We theorize this longitudinal shift through \emph{provisional governance}, \emph{delegation of oversight}, and a widening \emph{governability--assessability gap}: course rules and activity logs can render AI use visible without justifying valid assessment on student competence.
We contribute to CSCW by showing how the shifting division of both production and oversight between students and AI continually destabilizes instructor--student coordination and accountability, and by outlining lightweight, targeted coursework designs that elicit demonstrable disciplinary judgment rather than merely traceable tool use.
\end{abstract}



\maketitle

\section{Introduction}

Coursework in higher education is a widely adopted, asymmetric coordination practice between instructors and students.
Instructors specify learning objectives, assignments, and acceptable forms of assistance, students enact and account for their work through submitted artifacts, and instructors interpret those artifacts to identify learning gaps, provide formative feedback, and award grades.
Generative AI (GenAI) complicates this coordination as students increasingly turn to large language models (LLMs) to interpret assignments, generate solutions, draft text, and write code~\cite{Chen2025}. 
Even when students submit polished work and formally disclose their AI involvement, instructors can struggle to determine what students understand or can accomplish independently~\cite{Chang2026}. 
Consider an instructor in our study who watched students coordinate several AI models to assemble a literature review, cross-check citations, identify weaknesses, and iteratively revise the draft: the resulting paper contained few obvious errors, yet left the instructor unable to tell which academic contribution about the literature belonged to the students.
As GenAI evolves rapidly and shifts human work from direct execution toward prompting, monitoring, verifying, and integrating model outputs~\cite{tankelevitch2024metacognitive, lee2025impact}, instructors must repeatedly reconsider what submitted coursework from the students actually reflects about student learning.

From a CSCW perspective, coursework depends on sustained articulation work---the rules, norms, and documentation through which instructors and students align expectations and make respective responsibilities visible~\cite{schmidt1992taking}---as well as interpretive data work, through which educators make sense of activity records in relation to pedagogical goals~\cite{lu2021datawork}.
Course policies define acceptable divisions of labor, disclosure statements and draft histories document how work was produced, and grading translates those records into judgments of competence.
Because these socio-technical arrangements are situated and dynamic, emerging coursework practices can invalidate instructor assumptions about what a compliant submission or process log demonstrates, prompting instructors to revise course rules, accountability mechanisms, and assessment practices.

Instructors have responded to student GenAI use through tiered restrictions, differentiated task permissions, disclosure mandates, process documentation, and assessment redesign~\cite{smolansky2023educator, adnin2025undisclosed, farazouli2026navigating, perkins2024aias}.
While these practices demonstrate how educators establish boundaries around AI participation, studies of their effects primarily examined them within a specific time period~\cite{han2024teachers, harvey2025dont, ellis2025qualitatively, baggia2026university}, offering limited insight into whether governance and accountability mechanisms endure through repeated cycles of instructor--student interaction.
Research on technology appropriation shows that rules and practices evolve nonlinearly as users encounter unexpected uses and revise institutional routines~\cite{carroll2004completing, mendoza2007plateaus, mendoza2010software}. 
In AI-assisted coursework, however, we still know little about how repeated encounters with fast-changing student workflows reshape instructor interpretations of learning evidence, how instructors adapt their governance arrangements over multiple academic years, and why rules that initially appear workable later break down.
% faculty may similarly reassess their initial policies as they encounter new student practices and evaluate whether existing arrangements support their educational goals. Yet we know less about how these experiences reshape faculty judgments of student AI use, how faculty adapt their expectations and assessment practices, and how such changes, in turn, influence subsequent faculty-student interactions.
% Understanding AI-assisted coursework therefore requires attention to how faculty and students continually negotiate expectations, interpret evidence of learning, and adjust their practices over time.

To address this gap, we conducted a four-year longitudinal interview study with 21 university faculty members in mainland China across four annual waves (October 2023 to October 2026), with 18 participants completing all four waves.
Following the same educators over four consecutive years allowed us to trace how their interpretations of student cognitive engagement, their reliance on accountability artifacts, and their course governance practices co-evolved alongside fast-changing student AI practice in university coursework.
We investigated two research questions:

\textbf{RQ1.} How did faculty interpretations of students' cognitive engagement and credible evidence of learning in GenAI-assisted coursework evolve over time, and what experiences shaped these shifts?

\textbf{RQ2.} How did faculty adapt their course governance, accountability, and assessment practices in response to evolving student GenAI workflows, and what longitudinal trajectories emerged?

Our analysis identified a recurring three-stage trajectory among 12 of the 18 faculty members who completed all four waves: initial resistance gave way to selective accommodation, followed by renewed concern.
During the middle accommodation period, differentiated permissions, disclosure statements, and process logs made student AI use feel bounded and governable.
By the final wave, however, faculty described students chaining multiple AI models, including China- (e.g., DeepSeek) and US-based models (e.g., ChatGPT and Claude), to generate, verify, grade, and iteratively revise coursework.
Although these workflows produced accurate, error-free submissions, faculty doubted that polished outputs or workflow records still demonstrated the independent disciplinary reasoning assignments were meant to cultivate.
Meanwhile, three faculty who supported student AI use from Wave 1 converged on similar concerns by Wave 4, two medical faculty maintained consistent restrictions grounded in clinical accountability, and one consistently rejected AI's value in their discipline.
Together, these trajectories show that classroom AI governance does not progress linearly toward stable acceptance, but instead destabilizes whenever student workflows cross new boundaries of delegation.

We introduce three concepts to theorize this longitudinal breakdown.
First, \emph{provisional governance} captures course arrangements that initially appear workable because they rest on conditional assumptions about how students divide cognitive work with GenAI.
Second, \emph{delegation of oversight} describes workflows in which students enlist AI models to check, critique, grade, and revise AI-generated coursework, displacing the evaluative judgment instructors expected students to exercise.
Third, the \emph{governability--assessability gap} identifies the widening divergence between instructors' ability to regulate AI use through rules and disclosures and their confidence in assessing what students independently understand and can do.

This study contributes to CSCW in three ways.
Empirically, it provides four-year longitudinal evidence of how faculty--student governance and accountability norms shift as student AI workflows evolve from single-model generation to multi-model orchestration.
Conceptually, it explains why accountability mechanisms built around procedural transparency lose evidentiary force when oversight itself becomes delegable, extending CSCW understandings of articulation work and educational data work to AI-mediated assessment. 
Practically, it outlines socio-technical design directions, centered on lightweight, targeted coursework, that move educational platforms and course workflows beyond tracing tool use toward eliciting demonstrable field-specific academic competence.

% These findings contribute to CSCW by demonstrating how the shifting division of both production and oversight between students and AI continually reshapes faculty--student coordination, accountability, and assessment validity. Specifically, they show that rendering AI participation traceable is distinct from eliciting credible evidence of competence: beyond documenting how tools were used, educational systems and course designs must preserve structured opportunities for students to demonstrate the disciplinary judgments that coursework is intended to cultivate.

\section{Related Work}

Our study involves various research fields: classroom governance of student GenAI use, human--AI delegation and oversight, assessment validity and classroom data work, and longitudinal technology appropriation.
Together, these perspectives frame how evolving AI practices destabilize instructor--student coordination and accountability over time.

\subsection{Governing Student GenAI Use Through Rules and Disclosure}
\label{sec:rw-governance}

Instructor responses to student GenAI use are not merely individual attitudes toward new software; they reflect ongoing efforts to define acceptable assistance, clarify authorship, and preserve the pedagogical purpose of coursework.
Prior studies show that educators recognize instructional benefits as well as concerns on academic integrity, factual inaccuracy, student dependence, and bypassed learning~\cite{smolansky2023educator, kim2025examining, ellis2025qualitatively, farazouli2026navigating, baggia2026university}.
Evaluating these trade-offs requires looking beyond model accuracy alone.
Han et al.~\cite{han2024teachers} found that stakeholders evaluating GenAI in literacy education judged systems by their effects on learning rather than output quality alone, while Harvey et al.~\cite{harvey2025dont} distinguish technical harms in model outputs from sociotechnical harms emerging through interactions among students, instructors, institutional routines, and AI systems.
Faculty therefore have to consider what students did themselves, which skills an assignment should develop, and what submitted work can reveal about learning.

To coordinate AI participation without blanket prohibition, instructors increasingly rely on differentiated permissions, disclosure statements, process documentation, and assessment redesign~\cite{ellis2025qualitatively, farazouli2026navigating, smolansky2023educator}, alongside efforts to cultivate GenAI literacy---prompting, output verification, awareness of model limitations, and responsible use~\cite{long2020ai,annapureddy2025generative}.
From a CSCW perspective, these measures function as articulation work~\cite{schmidt1992taking}: formal and informal mechanisms meant to align expectations and make the division of labor between students and AI legible to graders.
Yet sustaining accountability through disclosure has proven fragile.
Adnin et al.~\cite{adnin2025undisclosed} show that students strategically conceal GenAI involvement while instructors combine rules, penalties, and trust to encourage honesty, and Zhang et al.~\cite{zhang2025secret} demonstrate that task characteristics and anticipated social judgment drive users' decisions to hide LLM use.
Even when students report their AI use openly, what an instructor can validly infer from a use statement shifts when students delegate different parts of an assignment to AI~\cite{balayn2026framework}.

% \subsection{Delegation to AI and Evidence of Student Learning}
\subsection{Human--AI Delegation, Fragile Oversight, and Learning Evidence}
\label{sec:rw-delegation}
Interactive GenAI systems reshape how people produce intellectual work.
AI writing tools support brainstorming, continuation, drafting, and revision by letting users accept, modify, or reject model suggestions~\cite{yuan2022wordcraft, gero2022sparks, dang2023choice}, while studies of AI-assisted academic reading, literature review, and programming show that users must formulate requests, understand model limits, evaluate responses, in order to decide how to use model outputs~\cite{wang2024evaluating, nguyen2024beginning, lee2022coauthor}.
Delegating parts of a task thus alters the cognitive work performed.
In university coursework, this shift raises a core accountability question: which steps did students delegate, which disciplinary decisions did they make themselves, and how do those decisions correspond to the competencies an assignment targets to cultivate?

% Writing systems support brainstorming, sentence continuation, drafting, and revision by letting users select, reject, or reshape model suggestions \cite{yuan2022wordcraft, gero2022sparks, dang2023choice}. Studies of AI-assisted academic reading, reviewing, and programming show that users may have to formulate requests, understand model limitations, evaluate responses, and decide how to use them \cite{wang2024evaluating, nguyen2024beginning, lee2022coauthor}. Delegating parts of a task can therefore change the kind of cognitive work users perform. For assessment, the relevant questions are which steps students delegate, which decisions they make themselves, and how those decisions relate to the competency an assignment targets.

Empirical studies of AI-assisted writing illustrate why output quality and underlying competence require separate evidence.
GenAI can raise speed and rated quality in professional writing~\cite{noy2023productivity}, yet experiments show individual improvements alongside reduced collective diversity~\cite{doshi2024creativity}, and co-writing with opinionated models shapes the arguments users hold and later endorse~\cite{jakesch2023opinionated}.
A polished coursework submission therefore indicates effective task completion, but reveals little on its own about independent contribution or durable learning of the students.

% Studies of AI-assisted writing show why the quality of an output and the process that produced it call for separate evidence. GenAI increased speed and rated quality in professional writing \cite{noy2023productivity}. Creative writing experiments found individual improvements alongside reduced diversity across outputs \cite{doshi2024creativity}. In another study, co-writing interfaces influenced the positions users expressed and later reported holding \cite{jakesch2023opinionated}. These findings concern task performance and expressed positions. An improved output can show that a task went better, while questions about individual contribution or longer-term competence require other evidence.

Human--AI collaboration research further highlights that working with GenAI shifts cognitive effort from direct execution toward metacognitive supervision---setting goals, monitoring outputs, verifying accuracy, and calibrating reliance~\cite{lee2025impact, tankelevitch2024metacognitive}.
However, CSCW and HCI decision-making studies demonstrate that human oversight is fragile: AI explanations can increase acceptance of flawed advice without improving joint performance~\cite{bansal2021whole}, users weigh verification effort against perceived task benefits~\cite{vasconcelos2023overreliance}, and eliciting an independent initial judgment is often necessary to curb overreliance~\cite{buccinca2021trust}.
In educational settings, Song et al.~\cite{song2026goodfences} found that self-directed language learners weigh accuracy, independence, and authenticity when deciding what to delegate, recognizing that performing a task independently can be essential to building skill. 
When students extend delegation beyond content generation to verification, critique, and revision via AI models, instructors lose evidence about whether students engaged in the coursework in ways that developed their academic competence.

% Research on human--AI interaction highlights that working with GenAI shifts cognitive effort toward metacognitive supervision, including setting goals, monitoring outputs, verifying accuracy, and calibrating reliance \cite{tankelevitch2024metacognitive, lee2025impact}. However, decision-making studies demonstrate that human oversight is fragile: explanations can increase acceptance of AI advice without improving joint performance \cite{bansal2021whole}, people weigh the effort of verification against perceived benefits \cite{vasconcelos2023overreliance}, and eliciting an initial independent judgment is often needed to curb overreliance \cite{buccinca2021trust}. In educational settings, Song et al. \cite{song2026goodfences} found that self-directed language learners weigh accuracy, independence, and authenticity when deciding what to delegate, recognizing that performing a task independently can be essential to building skill. When students delegate not only content generation but also verification and revision to AI models, instructors lose visibility into whether learners exercised the judgment an assignment was designed to cultivate.

% \subsection{Assessment as an Inference about Competence}
\subsection{Assessment Validity, Evaluative Judgment, and Classroom Data Work}
\label{sec:rw-assessment}

Assessment validity concerns whether available evidence supports the inferences instructors draw about student competence~\cite{kane2013validating, messick1995validity}.
Because carrying out a specific cognitive process is frequently the learning objective itself~\cite{harvey2025dont}, academic assessment research argues for prioritizing valid assurance of learning over misconduct detection alone~\cite{ali2026assessment, dawson2024validity, swiecki2022assessment}.
A coursework submission that satisfies course AI policies can still leave open what a student understands or can perform independently.

% Assessment validity concerns whether available evidence supports intended inferences about a student's competence \cite{kane2013validating, messick1995validity}. Because carrying out a specific cognitive process is often itself a learning objective \cite{harvey2025dont}, assessment scholarship emphasizes aligning observations with target competencies and prioritizing assurance of learning over misconduct detection alone \cite{ali2026assessment, dawson2024validity, swiecki2022assessment}. Accurate work that complies with course AI rules can still leave open what a student knows or can do independently.

Formative assessment and feedback theory emphasize that learning depends on a student's capacity to compare their academic performance against field-specific standards, identify gaps, and act accordingly to improve~\cite{sadler1989formative, nicol2006formative, boud2013feedback, shute2008feedback}.
Central to this process is \emph{evaluative judgment}---the ability to appraise the quality of one's own and others' work~\cite{tai2018evaluative}.
While students can practice evaluative judgment by critiquing AI outputs and justifying revisions, contemporary models can now perform comparisons, diagnose weaknesses, and propose fixes themselves, leading to calls for assessment to target how students judge both outputs and AI use~\cite{bearman2024evaluative}.
Similarly, Ebrahimzadeh et al.~\cite{ebrahimzadeh2026coauthorship} distinguish producing AI-assisted content from \emph{coauthorship integrity} and \emph{epistemic ownership}---understanding submitted work and standing behind the claims in submitted work.

CSCW research on educational infrastructures clarifies why collecting more process records does not automatically solve this inference problem.
As Lu et al.~\cite{lu2021datawork} show in their study of classroom data work, interpreting digital traces of student activity is itself interpretive labor through which teachers negotiate care, control, and pedagogical meaning.
Viewed alongside articulation work~\cite{schmidt1992taking}, disclosure statements, prompt logs, and revision histories are coordination artifacts whose evidentiary force depends on shared assumptions about how work was done.
A revision log may confirm that a draft underwent multiple edits while leaving unresolved whether the student or another AI model identified the flaw and applied disciplinary criteria.

% Formative assessment and feedback theory emphasize that learning depends on learners comparing their performance against a standard, diagnosing gaps, and acting to improve their work \cite{sadler1989formative, nicol2006formative, boud2013feedback, shute2008feedback}. Central to this process is \textit{evaluative judgment}---the capacity to appraise the quality of one's own and others' work \cite{tai2018evaluative}. While students can practice evaluative judgment by critiquing AI outputs and justifying revisions, AI models can now perform comparisons, critique drafts, and propose fixes themselves, prompting calls for assessment to target how students judge both outputs and AI use \cite{bearman2024evaluative}. Similarly, Ebrahimzadeh et al.'s notions of \textit{coauthorship integrity} and \textit{epistemic ownership} distinguish producing AI-assisted content from understanding and standing behind it \cite{ebrahimzadeh2026coauthorship}. From a CSCW perspective, interpreting records of activity is itself interpretive work \cite{lu2021datawork}: a revision log may show what changed in a draft while leaving open who diagnosed the flaw or applied disciplinary standards.

% \subsection{From Technology Adoption to Longitudinal Appropriation and Governance}
\subsection{Nonlinear Appropriation and the Durability of AI Governance}
\label{sec:rw-appropriation}
Technology appropriation research emphasizes that people do not adopt or reject tools once and for all; they interpret technologies, adapt practices, and renegotiate rules over time---sometimes using them in ways their creators never intended. 
Carroll~\cite{carroll2004completing} characterizes appropriation as mutual adaptation between technologies and user routines, while Dix~\cite{dix2007designing} highlights unanticipated uses that emerge in practice.
Post-adoption studies similarly show that users revisit and revise system features after initial implementation~\cite{jasperson2005postadoptive,sun2012revisions}.
Practice-based and multilevel accounts situate these changes within lived work settings~\cite{orlikowski2000practice}, showing how discrepancies between expectations and experience interrupt established routines and trigger renewed adaptation~\cite{tyre1994windows} across individuals, groups, and institutions~\cite{burtonjones2007multilevel}.

% Technology appropriation describes how people interpret technologies, adapt their practices, and incorporate technologies into their activities over time. Carroll emphasizes how technologies and users' practices adapt to one another \cite{carroll2004completing}, while Dix highlights uses that designers did not anticipate \cite{dix2007designing}. Users continue to adopt, extend, and revise features after implementation \cite{jasperson2005postadoptive,sun2012revisions}. Practice-based accounts emphasize the situations in which people use technology \cite{orlikowski2000practice} and how discrepancies can interrupt routines and prompt people to adapt them again \cite{tyre1994windows}. Changes can also spread across individuals, groups, and institutions \cite{burtonjones2007multilevel}.

Crucially, appropriation trajectories are often nonlinear.
Mendoza et al.'s longitudinal studies in educational settings documented periods of apparent stability followed by late-stage disruption and rejection long after adoption~\cite{mendoza2007plateaus, mendoza2010software}.
In AI-assisted coursework, governance is doubly dynamic: instructors continually recalibrate rules against rapidly improving models, multi-model student workflows, and shifting institutional norms.
Prohibitions, tiered permissions, and disclosure mandates~\cite{adnin2025undisclosed} can make AI use feel manageable under specific assumptions about student behavior and help instructors to see how AI was used and hold students accountable to course rules, even as it becomes harder to infer competence from the work. 
Yet less research has paid attention to whether these arrangements continue to support assessment as students change how they work with AI.

Despite rapid growth in GenAI education research, a recent systematic review underscores the scarcity of longitudinal evidence on university educators~\cite{baggia2026university}.
Existing longitudinal studies have focused primarily on teachers' own tool use rather than their governance of student AI workflows: Zhou et al.~\cite{zhou2026longitudinal} followed university physical-education instructors across three waves over one year to examine personal GenAI adoption and professional competence, and Keppler et al.~\cite{keppler2025making} examined how K--12 teachers iteratively explored ChatGPT for lesson preparation.
Little empirical work has traced the same university instructors across multiple years to examine how repeated encounters with maturing student AI practices reshape their judgments of learning evidence and destabilize classroom governance.
Our four-wave study addresses this gap by tracking how instructors' interpretations of student cognitive engagement and their governance arrangements co-evolved from 2023 to 2026.

\section{Method}

To trace how instructor--student governance, accountability practices, and interpretations of learning evidence co-evolved from 2023 to 2026, we conducted a four-year longitudinal interview study with university faculty in mainland China.
Below, we detail our study design, sampling and retention, interview procedures, ethical safeguards, and analytical approach.

% \subsection{Research Design}
\subsection{Longitudinal Qualitative Design and Study Context}
\label{sec:method-design}
We conducted a longitudinal qualitative study with four annual waves of semi-structured interviews each October from 2023 to 2026 (Wave~1: October 2023; Wave~2: October 2024; Wave~3: October 2025; Wave~4: October 2026).
Focusing on university faculty enabled us to examine one side of an asymmetric classroom coordination relationship: how faculty interpreted students' cognitive engagement and credible evidence of learning over time (RQ1), and how they adapted course rules, disclosure mechanisms, and assessment practices in response (RQ2).
Tracking the same instructors across four consecutive academic years allowed us to link shifts in governance and evaluative judgment to concrete teaching encounters and evolving student workflows.

Conducting the study in mainland China across 2023--2026 also captured a rapidly shifting GenAI ecosystem.
Whereas Wave~1 interviews centered largely on early encounters with US-based tools such as ChatGPT, by Wave~4 (October 2026) both China-based models (e.g., DeepSeek) and US-based models (e.g., ChatGPT and Claude) had matured into highly capable, routinely accessible coursework assistants.
Maintaining a consistent core interview protocol across all four waves while adding tailored follow-up questions in Waves~2--4 enabled both within-case longitudinal tracking and cross-case comparison of governance trajectories.

% We conducted a longitudinal qualitative study with four annual waves of semi-structured interviews from 2023 to 2026. We examined how university faculty in mainland China interpreted students' cognitive engagement and evidence of learning in GenAI-assisted coursework over time, and what informed those interpretations (RQ1). We also traced changes in faculty teaching and governance practices and identified trajectories across participants (RQ2). Repeated interviews let us relate changes in faculty judgments and practices to the teaching experiences and student AI use that participants described. We kept the core interview topics consistent across waves and used follow-up questions to ask when and why changes occurred. We compared accounts within each case to trace individual trajectories and across cases to identify recurring patterns and differences.

% \subsection{Participants}
\subsection{Participant Sampling, Retention, and Attrition}
\label{sec:method-participants}
We recruited participants in Wave~1 (October 2023) using purposive maximum-variation sampling through university faculty mailing lists, academic communities, professional networks, and public recruitment notices.
Recruitment materials described the study as examining GenAI and university teaching, inviting instructors regardless of their stance toward AI.
To capture varied institutional and pedagogical contexts, we sought diversity across gender, age, academic discipline, and campus geographic setting---specifically sampling instructors working at both \emph{central-region} (C) campuses situated within the conventional political and economic core districts of their host cities and \emph{peripheral-region} (P) campuses located outside those urban cores (e.g., roughly 40~km from the city center).
Participants received 35~CNY (approximately 5~USD) per completed interview as a modest token of appreciation consistent with local academic norms.

% We used purposive maximum-variation sampling. During Wave 1 in 2023, we distributed invitations through university faculty mailing lists, faculty communities, academic networks, and public recruitment notices. Recruitment materials described the study as focusing on GenAI and university teaching. Faculty could participate regardless of their position on AI. We sought eligible participants of different genders, ages, and teaching disciplines, as well as faculty working at urban and rural universities, to capture a range of teaching experiences. We recruited 21 faculty members in Wave 1 and invited them to take part in three annual follow-up interviews. Participants received approximately 5 US dollars per interview.
Eligibility at Wave~1 required participants to: (1) be at least 18 years old; (2) hold a faculty appointment with teaching duties at a university in mainland China; (3) have direct experience guiding or assessing student coursework or academic projects; (4) be familiar with GenAI and have opportunities to observe student AI use; and (5) be able to complete interviews and willing to be contacted for annual follow-ups.
We excluded university administrators without teaching duties, individuals lacking direct coursework assessment experience, those unable to describe observations of student GenAI use, those unable to provide informed consent, and those who did not plan to work in higher education long term.

% To be eligible, participants had to (1) be at least 18 years old; (2) be employed at a university in mainland China and have teaching duties at Wave 1; (3) have direct experience working with students on, guiding, or assessing their coursework or other academic work; (4) be familiar with GenAI and have opportunities to observe students using it; and (5) be able to complete the interviews and willing to be contacted in later waves. We excluded (1) university administrators and other staff without teaching duties; (2) individuals without direct experience working with students or assessing their learning or coursework; (3) those unable to describe relevant observations of students' GenAI use in their teaching; (4) those unable to provide informed consent or complete the Wave 1 interview; and (5) those who did not intend to remain in education long term.

We enrolled 21 faculty members at Wave~1 (10 women and 11 men, aged 28--56 at enrollment, all holding doctoral degrees) spanning 14 disciplines: anthropology, architecture, biology, botany, chemistry, computer science, creative writing, mathematics, mechanical engineering, medicine, oceanography, philosophy, physics, and sociology.
Several participants shifted between central- and peripheral-region settings over the four-year period after relocating to institutions in different regions.
Eighteen participants completed all four annual waves, yielding an 85.7\% retention rate.
Three participants withdrew from formal annual interviews over the course of the study: P20 withdrew prior to Wave~2 following a job change, P17 withdrew prior to Wave~3 following a job change, and P12 withdrew prior to Wave~3 for health reasons.
Because these departures stemmed from personal and career transitions unrelated to the study and minimally altered sample diversity, we anchored our trajectory classification in the 18 complete cases.
Table~\ref{tab:participants} summarizes participant demographics, campus regions, longitudinal retention, and governance trajectories.

% The 21 faculty members recruited at Wave 1 included 10 women and 11 men, ranging in age from 28 to 56 at the time of the first interview, and all held doctoral degrees. Their disciplines spanned creative writing, medicine, physics, philosophy, computer science, chemistry, mathematics, botany, mechanical engineering, architecture, oceanography, anthropology, biology, and sociology, with several participants relocating to institutions in different regions during the study. Eighteen participants completed all four waves, yielding a retention rate of 85.7 percent. P20 withdrew at Wave 2 and P17 withdrew at Wave 3 after job changes that made further interviews unfeasible, while P12 withdrew at Wave 3 for health reasons. Because these departures were largely unrelated to the study and did little to alter the demographic composition of the remaining sample, we based our trajectory classification on the 18 complete cases. Table~\ref{tab:participants} provides further details.

\begin{table}[t]
  \caption{Participant Demographics, Campus Regions, Longitudinal Retention, and Governance Trajectories Across Four Annual Waves (October 2023--2026). 
  Age is reported at Wave~1. Region codes denote central-region (C) and peripheral-region (P) campuses; asterisks (*) mark withdrawal from formal annual interviews (all three withdrawn participants completed a brief post-Wave~4 check-in). Trajectory labels: \emph{Recurring} = initial resistance $\rightarrow$ selective accommodation $\rightarrow$ renewed concern; \emph{Early Support} = early support $\rightarrow$ renewed concern; \emph{Restriction} = consistent restriction; \emph{Dismissal} = consistent dismissal.}
\label{tab:participants}
\begin{tabular}{@{}l c c l c c c c c@{}}
    \toprule
    \textbf{ID} & \textbf{Gender} & \textbf{Age} & \textbf{Discipline} & \textbf{W1} & \textbf{W2} &  \textbf{W3} &  \textbf{W4} & \textbf{Trajectory} \\
    \midrule
    P1 & F & 35 & Creative Writing & C & C & C & C & Recurring \\
    P2 & M & 38 & Medicine & P & P & C & P & Restriction \\
    P3 & F & 42 & Physics & C & C & C & C & Early Support\\
    P4 & M & 40 & Philosophy & P & P & P & P & Recurring\\
    P5 & M & 28 & Computer Science & P & P & C & C & Recurring\\
    P6 & F & 29 & Chemistry & C & C & C & C & Recurring\\
    P7 & F & 31 & Mathematics & C & C & P & P & Recurring\\
    P8 & M & 34 & Botany & P & P & P & P & Recurring\\
    P9 & F & 45 & Medicine & C & C & C & C & Restriction \\
    P10 & F & 44 & Mathematics & P & P & P & P & Recurring\\
    P11 & M & 34 & Mechanical Eng. & C & C & C & C & Recurring\\
    P12 & M & 56 & Architecture & P & P & * & * & Withdrew (Y3; health) \\
    P13 & F & 51 & Oceanography & C & C & C & C & Recurring\\
    P14 & M & 29 & Computer Science & P & P & P & P &Early Support\\
    P15 & F & 35 & Computer Science & C & C & C & C &Early Support\\
    P16 & M & 33 & Anthropology & P & P & P & P & Recurring\\
    P17 & F & 29 & Mathematics & C & C & * & * & Withdrew (Y3; job change)\\
    P18 & M & 28 & Biology & P & P & C & C & Recurring\\
    P19 & M & 36 & Philosophy & P & P & C & P & Dismissal\\
    P20 & F & 29 & Sociology & C & * & * & * & Withdrew (Y2; job change)\\
    P21 & M & 30 & Anthropology & P & P & P & C & Recurring\\
    \bottomrule
  \end{tabular}
\end{table}

% \subsection{Interview Procedure}
\subsection{Four-Wave Interview Protocol and Translation}
\label{sec:method-protocol}
We conducted one interview wave every October from 2023 to 2026, either in person or via video call depending on participant availability, with each session lasting approximately 45 to 65 minutes.
Following Wave~4, in accordance with our IRB protocol and participants' prior consent, we contacted the three participants who had withdrawn (P12, P17, and P20) for a brief post-study check-in to examine whether attrition might have obscured divergent trajectories.
We used these check-ins strictly as a descriptive safeguard and excluded them from formal trajectory classification.

% We conducted one wave of semi-structured interviews per year from 2023 to 2026. Interviews took place in person or by video call, depending on participants' circumstances, and lasted approximately 45 to 65 minutes. After Wave 4, we also contacted the three participants who had withdrawn (P12, P17, and P20) for brief follow-up checks to assess whether attrition might have affected our main longitudinal findings; we used these follow-ups solely as a descriptive check and excluded them from trajectory classification.
Across all four waves, the semi-structured protocol covered five core areas: (1) concrete observations of how students used GenAI in coursework; (2) participants' evaluations of student AI use and the criteria informing those judgments; (3) perceived effects of GenAI on learning processes, skill development, and evidence of competence; (4) changes made to course rules, disclosure requirements, and assessment practices; and (5) expectations for GenAI's future role in higher education.
In Waves~2 through 4, we added additional individualized follow-up questions based on each participant's prior-wave interviews, asking whether their views, teaching practices, or observations of students' AI use had changed.
Whenever participants reported changes in judgment or classroom policy, we asked when the change occurred, what concrete teaching incidents led to it, and whether it stemmed from evolving model capabilities, new student workflows, institutional guidelines, or instructors' own AI experience.
This approach anchored each year's account in concrete teaching experiences and enabled us to trace changes within each case over time.
Appendix~\ref{app:interview-outline} provides the complete interview outline.

With participant consent, all formal interviews were audio-recorded and transcribed verbatim within 24 hours.
All interviews and primary analyses were conducted in Chinese so participants could articulate nuanced pedagogical reasoning in their primary working language.
The first author translated selected quotations into English, and the second author checked every translated excerpt against the original Chinese transcripts, resolving colloquial, metaphorical, or culturally situated expressions through joint discussion.

\subsection{Research Ethics, Data Protection, and Positionality}
\label{sec:method-ethics}
The Institutional Review Board of [anonymized institution name] approved this study prior to data collection.
Before Wave~1, we obtained written informed consent detailing the study purpose, recording procedures, data handling, potential risks, compensation, and right to withdraw, and we reconfirmed consent at the start of every subsequent wave.
Participants could skip any question or pause or terminate an interview without penalty while retaining compensation for completed portions.
Although participants could withdraw from annual formal interviews at any time---at which point formal interviewing ceased and prior records were retained only under the terms of their consent---both the IRB protocol and initial consent explicitly permitted a single brief, optional post-study check-in to assess attrition effects.
To minimize longitudinal re-identification risk across four years of data, we assigned anonymized identifiers (P1--P21) throughout the paper and omitted university names, department affiliations, academic ranks, and other identifiable details.

In accordance with ethical standards for human-subjects research and ACM policy on AI use, no interview audio recordings, verbatim transcripts, or other identifiable human-subjects materials were submitted to third-party generative AI services that retain, store, or train on user data.
During manuscript preparation, we used Google Gemini Neon solely for English copy-editing and grammar checking on non-sensitive author-written prose; all conceptual framing, qualitative analysis, and final text remain the sole responsibility of the authors.

We maintained a reflexive approach regarding our positionality as higher-education researchers studying peer faculty.
The researchers who conducted interviews and analysis had no prior direct professional relationships or conflict of interests with participants.
Recognizing that our own experiences with GenAI, educational technology, and higher education assessment could shape both the interview questions and their interpretation, we held regular discussions across waves and consistently returned to original Chinese transcripts and conversational context whenever our consensus of the interpretations diverged.

\subsection{Longitudinal Thematic and Case Analysis}
\label{sec:method-analysis}
We combined reflexive thematic analysis~\cite{braunclarke2019reflecting} with longitudinal qualitative case analysis~\cite{saldana2003longitudinal}.
All formal interviews across all 21 participants were used in our thematic analysis, while our trajectory analysis was conducted on the 18 participants who completed all four waves (with the three withdrawn cases and their post-Wave~4 check-ins serving solely to verify that attrition did not alter the core longitudinal patterns).

First, two researchers independently conducted open, reflexive coding of the Chinese transcripts, attending to instructors' evaluative criteria, observations of student workflows, interpretations of learning evidence, and classroom governance and accountability practices.
Consistent with reflexive thematic analysis~\cite{braunclarke2019reflecting}, the researchers met regularly to compare interpretations, surface tensions, and retain multiple interpretations whenever a passage supported more than one.
Second, we constructed chronological within-case profiles for each of the 18 complete participants, tracking shifts across Waves~1--4 in overall stance, evidentiary criteria, observed student AI practices, and course rules.
This within-case comparison identified which views and practices persisted, which changed, and when transitions occurred.
Finally, we compared within-case timelines across participants to identify recurring and divergent trajectories, allowing stage transitions to occur in different waves for different instructors.
Both researchers independently reviewed all 18 case timelines against the full transcripts and reached consensus on the final trajectory classifications.

\section{Findings}
\label{sec:findings}

Across four annual waves (2023--2026), instructors repeatedly recalibrated classroom rules, accountability artifacts, and grading expectations as student GenAI workflows evolved.
Below, we map the four longitudinal trajectories across our sample, trace the dominant three-stage shift from prohibition to accommodation to renewed concern, and examine how divergent trajectories clarify what anchors or destabilizes classroom governance.

% \subsection{Attrition, the Recurring Trajectory, and Other Patterns}
\subsection{Overview of Longitudinal Governance Trajectories}
\label{sec:findings-overview}

\begin{figure}[t]
  \centering
  \includegraphics[width=\linewidth]{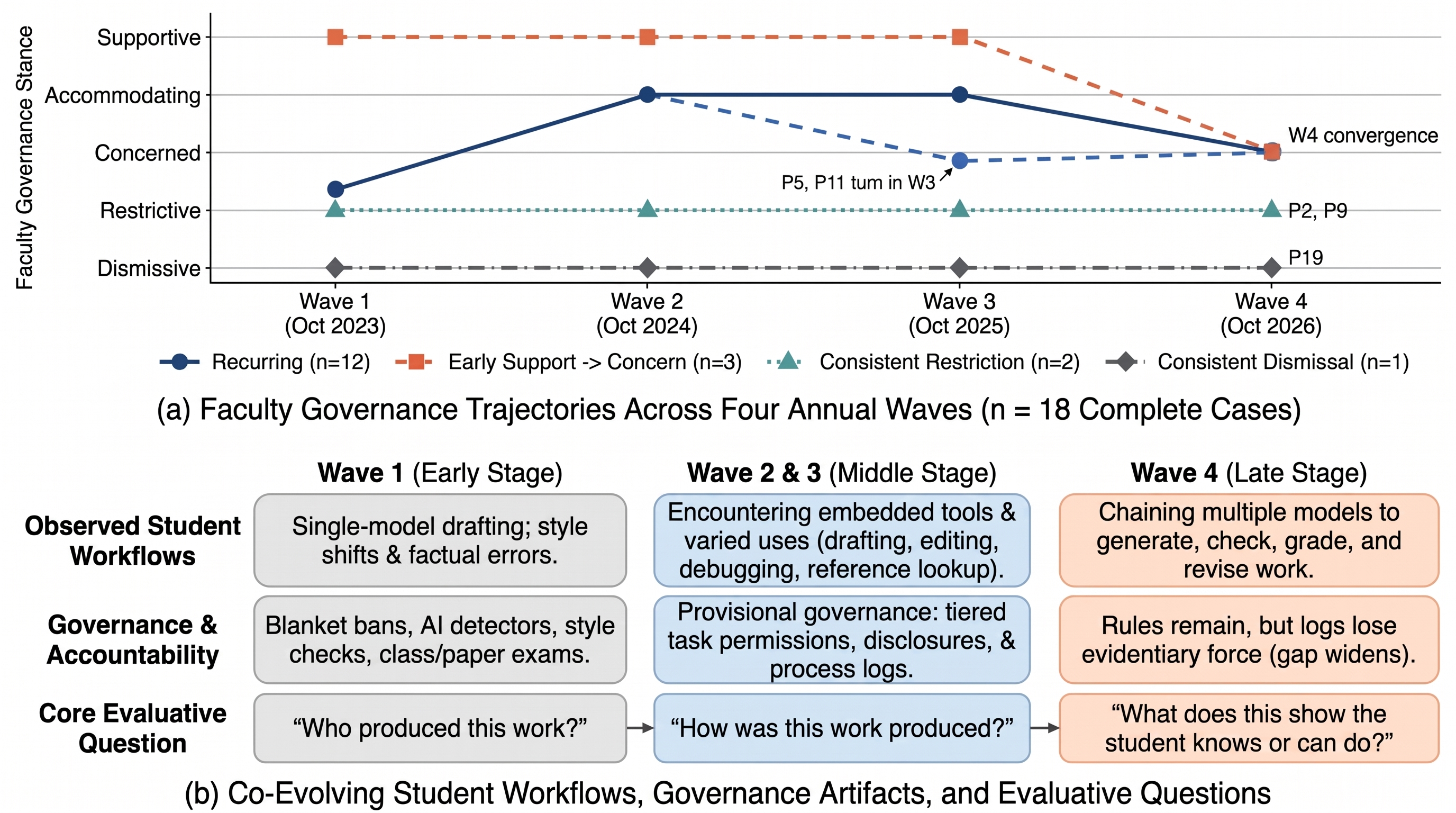}
  \caption{Longitudinal faculty governance trajectories and co-evolving classroom practices across four annual waves (October 2023--2026). (a) Trajectory paths for the 18 participants who completed all four waves (excluding P12, P17, and P20, who withdrew from annual interviews but reported broadly comparable shifts in post-Wave~4 check-ins). (b) Aligned shifts in observed student AI workflows, classroom governance and accountability mechanisms, and instructors' central evaluative questions across early, middle, and late stages.}
  \label{fig:trajectories}
\end{figure}

\subsubsection{The Dominant Trajectory and Divergent Paths}
Among the 18 participants who completed all four waves, 12 followed a recurring three-stage trajectory from initial resistance through selective accommodation to renewed concern (P1, P4--P8, P10, P11, P13, P16, P18, and P21).
Three participants supported student GenAI use from the outset before converging on similar concerns by Wave~4 (P3, P14, and P15).
Two maintained relatively consistent restrictions across all four years (P2 and P9), and one consistently dismissed GenAI's relevance to their discipline (P19).
Brief post-Wave~4 check-ins with the three participants who withdrew from formal annual interviews (P12, P17, and P20) reflected broadly comparable shifts and gave no indication of an uncaptured trajectory.
Figure~\ref{fig:trajectories} summarizes these four trajectories alongside the concurrent shifts in student AI workflows, governance artifacts, and evaluative questions across Waves~1--4.

Within the dominant trajectory, the early stage generally aligned with Wave~1 (2023), when instructors criticized and restricted student AI use.
The middle stage spanned Waves~2 and 3 (2024--2025), as instructors became more receptive to specific AI uses and thus revised course rules and disclosure practices.
The late stage broadly corresponded to Wave~4 (2026), when concerns resurfaced as student workflows outpaced those governance arrangements.
Transition timing varied by roughly one wave across individuals; P5 and P11, for instance, voiced renewed concern as early as Wave~3, with P11 noting: \textit{``I found that my students have learned to use AI to achieve the best results, rather than using it to learn deeply.''}

P6's four-year record illustrates how an instructor's underlying evidentiary standard---independent thinking---remained stable even as their perspectives of permissible AI uses shifted dramatically.
In Wave~1, P6 rejected student AI use outright: \textit{``I am opposed to students using AI while working. This kind of thing erodes children's critical thinking and independent thinking ability.''}
By Wave~2, P6 permitted question framing before research and checking flaws afterwards:
\begin{quote}
``Before starting their research, they can use AI to organize their questions and ideas, or after research they can use AI to find bugs in their research. I don't think there's a problem with that.''
\end{quote}

In Wave~3, P6 went further, treating productive AI use as a useful scholarly skill:
\begin{quote}
``I think children should learn how to use AI, to use it to achieve the best results, for instance to understand substances in nature, where AI can provide a lot of reference material.''
\end{quote}

By Wave~4, however, P6 doubted that students' growing fluency in working with AI translated into genuine human comprehension:
\begin{quote}
``I think the important thing is that AI has brought something quite bad. I feel that in the end my students still haven't really thought for themselves. A few years ago they had AI write everything directly; a few years later they've learned how to use AI to write a good paper, for example strategies for breaking down a task, but they still haven't thought for themselves. You could say there's been some progress, but not much.''
\end{quote}

P6 exemplifies the dominant trajectory: P6 had accepted AI for framing questions, checking errors, and gathering references, yet later reconsidered its value once students improved AI coordination skills while evidence of exercising independent thinking became untraceable.

\subsubsection{Disciplinary Anchors and Participant Variation}
Across the 18 complete cases, trajectories showed no clear associations with gender, age, or central- versus peripheral-region institution location.
The clearest disciplinary clustering appeared in medicine: both medical instructors (P2 and P9) maintained consistent restrictions across all four waves, emphasizing clinical responsibility, the stakes of error, and students' unassisted mastery of core knowledge and research process.
Similarly, three early supporters (P3, P14, and P15), professors in physics or computer science, imply that familiarity with computing technologies may link to smoother acceptance of AI use.
Yet discipline did not determine trajectory: P5, also a computer science professor, followed the recurring three-stage trajectory, and instructors in mathematics and philosophy likewise diverged across paths.

% The trajectory groups among the 18 complete cases varied in size, with no clear differences by gender, age, urban or rural location, or educational background. The clearest disciplinary pattern appeared among medical faculty P2 and P9, whose restrictive attitudes remained relatively stable. Both emphasized professional responsibility, the consequences of error, and students' personal mastery of core knowledge and research processes, which helps explain their reluctance to relax restrictions compared with participants in other disciplines.

% P3, P14, and P15, who supported AI from Wave 1, came from physics and computer science; two were computer science professors, suggesting a possible link between familiarity with computing technology and earlier acceptance. At the same time, trajectories varied within disciplines: P5, another computer science professor, moved from resistance to selective accommodation and then to renewed concern, and participants in mathematics and philosophy also followed different trajectories.

% \subsection{The Recurring Three-Stage Trajectory}
\subsection{The Recurring Three-Stage Governance Trajectory}
\label{sec:findings-recurring}

In this section, we describe the three stages in the dominant trajectory and our findings.

% \subsubsection{Early Stage: Protecting Independent Learning and Attribution}
\subsubsection{Early Stage: Blanket Prohibition to Protect Learning and Attribution}
In Wave~1, all 12 instructors in the recurring trajectory opposed student GenAI use to safeguard activities they regarded as foundational to learning and to preserve submitted work as credible evidence of student competence.
Every instructor in this group worried that AI would bypass core academic training---reading, reasoning, writing, coding, revising, and troubleshooting independently.
P5 stated, \textit{``You have to read yourself, think for yourself, write your own code, come up with your own questions. That process is what I call learning, not a result,''} while P7 observed, \textit{``It lets students obtain high quality results while bypassing the necessary practice, mistakes, and reflection.''}
P10 framed the loss in terms of disciplinary inquiry:
\begin{quote}
``I think learning ability, especially in mathematics, is about exploration, not about arriving at some final answer at the end, so AI is actually replacing that exploration, which I think is really not good.''
\end{quote}

Nearly all 12 reported that suspected AI involvement disconnected the link between submitted coursework and individual attribution.
P4 explained how authorship ambiguity undermined grading:
\begin{quote}
``If I assume AI was deeply involved in producing the final work, I can't tell which parts came from the student, or whether the work truly reflects their knowledge and ability, so how am I supposed to grade the student? This is academic dishonesty.''
\end{quote}

Instructors frequently equated unauthorized AI assistance with ghostwriting or cheating.
As P11 asked, \textit{``Work that's cheated on, meaning work the student didn't do themselves but had AI do for them, how can that be given a grade?''}
At this stage, academic integrity and assessment validity were tightly coupled: without confidence in human authorship, grades lose meaning.

To preserve attribution and learning opportunities, all 12 imposed blanket bans in Wave~1.
P10 argued, \textit{``This stuff will only corrupt our students and lead them astray. It should be banned entirely from teaching and learning.''}
P16 prohibited GenAI \textit{``in any course task, including writing, reading summaries, or problem solving,''} and P18 treated unauthorized use \textit{``directly as a violation of course rules or academic integrity requirements.''}
These rules drew no distinction among brainstorming, copy-editing, and full generation; as P5 summarized, \textit{``No AI use is allowed at any stage.''}

Enforcing prohibition required substantial monitoring and redesigned assessment workflows.
All 12 combined rules with detection and deterrence: \textit{``using AI-generated content detection tools''} (P4), \textit{``paying attention to writing style''} (P16), spotting \textit{``unusual changes in code structure or language level''} (P5), \textit{``comparing current assignments with the student's previous performance''} (P7), and \textit{``asking students suspected of AI use to explain their process of completing the work''} (P13).
Warning that AI use could be detected often acted as a deterrent on its own; P11 remarked, \textit{``Actually, just telling students I'll be checking for AI use is enough to noticeably reduce how much they use it. You can already tell from the writing style alone.''}
When violations were confirmed or strongly suspected, P1, P4, and P8 applied formal sanctions, as P1 detailed:
\begin{quote}
``When I find or strongly suspect a student has used AI without permission, depending on severity, I may lower the grade, require the work to be redone, give a zero, record the violation, or refer it to the department's or university's academic integrity process.''
\end{quote}

Most of the 12 also shifted assessment formats to physically limit AI access.
P8 noted, \textit{``You can increase the proportion of grades that come from writing completed in class, since that's harder to cheat on with AI,''} while P10 favored \textit{``paper-and-pen exams, in-class tasks, and oral explanations, I think these are all better, or you can restrict internet access, to solve the problem at the root.''}
Even under blanket bans, P5 through P8 began requesting intermediate artifacts because final submissions alone no longer demonstrate competence; P6 asked students \textit{``to provide more evidence of how the work was completed,''} which P7 specified as \textit{``submitted drafts, revision history, code development process, reading notes, or intermediate results, anything that proves it's their own work.''}

Concerns over reliability, equity, and pedagogical order reinforced early resistance.
Five instructors (P5, P7, P11, P13, and P16) warned of \textit{``factual errors, fabricated information, and unreliable reasoning''} (P5), noting that \textit{``students who use AI for help are often also the ones least able to verify its output, so AI introduces incorrect knowledge into the learning process''} (P11).
P16 highlighted resource disparities across students:
\begin{quote}
``Different students vary in the model versions, paid resources, device conditions, and AI skills available to them. Some students may not even be able to use AI at all, so AI could become a new source of educational resource inequality.''
\end{quote}

Meanwhile, P4, P16, and P21 described a broader destabilization of classroom coordination, making it \textit{``harder for teachers to continue controlling how students complete tasks, and causing many traditional assignments and assessments to lose their original function''} (P21) and provoking \textit{``a sense that the whole order was collapsing''} (P16).
Looking back during Waves~2 and 3, nearly all 12 acknowledged that early resistance had also been influenced by professional anxiety masked as integrity enforcement:
\begin{quote}
``Even though I don't really want to admit it, I feel that in the earliest stage I had something of a stress reaction. What I was actually, subconsciously worried about was that once AI could complete tasks like writing, programming, summarizing, and problem solving, tasks long regarded as important learning goals, why would these abilities still be worth students learning themselves, and what would there still be for professors to do. It was a kind of fear of being replaced, but consciously, all I said was things about academic ethics.'' (P16, Wave 2)
\end{quote}

Taken together, Wave~1 prohibitions functioned less as durable classroom governance than as a defensive attempt to preserve attribution and instructional authority: instructors relied on bans, stylistic suspicion, and ad-hoc policing because they lacked shared norms for separating legitimate AI assistance from bypassed learning.

\subsubsection{Middle Stage: Conditional Accommodation via Rules and Disclosure}
During Waves~2 and 3, all 12 participants in the recurring trajectory replaced blanket bans with conditional accommodation.
P18 reflected that early prohibitions had been overly rigid:
\begin{quote}
``I think maybe before I was a bit too biased against AI, a bit too strict and severe. That said, overall, if students just used AI to slack off entirely, I definitely wouldn't be happy about that, but honestly, if students can use AI well, I think it's actually not bad.''
\end{quote}

This shift was driven by both pragmatic pressures and first-hand experience.
All 12 concluded that total bans were unenforceable once GenAI entered routine digital tools.
P1 noted in Wave~2, \textit{``AI adoption is unavoidable. Opposing it doesn't do any good either. We might as well think about strategies instead,''} and by Wave~3, P5 observed that \textit{``AI has gradually become embedded in society, in search, office work, programming, writing, and other everyday digital tools, gradually forming the learning environment itself.''}
Observing legitimate student uses (P5, Wave~2: \textit{``I found that a lot of my students have been using AI for a long time, and it's not the way I imagined, all for cheating''}), benefiting from AI personally (P4, Wave~3: having \textit{``personally benefited from AI''}; P7, Wave~2: \textit{``I understand AI a lot better than I used to. I feel like I was a bit biased before. It's actually quite useful''}), and seeing that feared instructional collapse did not materialize softened initial opposition.
As P16 recalled in Wave~2:
\begin{quote}
``I used to worry that eventually AI would be able to do everything, and then what would be left for me to do, wouldn't students just learn directly from AI instead? But now I see that's not how it's turned out. It's not really a problem.''
\end{quote}

Most importantly, instructors became willing to permit selective AI use as they came to view emerging course policies and practices as providing a workable basis for attributing student effort.
In Wave~1, P18 had linked blanket bans to \textit{``lacking alternative approaches, not knowing how to judge student contribution, how to evaluate AI-assisted work, and lacking clear course and institutional norms.''}
By Waves~2 and 3, disclosure statements, process explanations, oral checks, and in-class assessments made AI participation feel tractable.
As P1 explained in Wave~3:
\begin{quote}
``The softening of my attitude toward AI mainly came from the gradually forming institutions. Once things like AI disclosure, process-based explanation, and in-class evaluation, these AI-era practices, gradually became established, it seemed like using AI no longer posed as much harm.''
\end{quote}
P13 and P18 similarly remarked in Wave~2 that \textit{``AI gradually became governable,''} while P10 moved from outright prohibition in Wave~1 to regulating permitted uses and student accountability in Wave~2.

All 12 established differentiated permissions aligned with pedagogical goals, distinguishing foundational skill training from permissible assistance.
In Wave~3, P10 sought to \textit{``set different boundaries for use based on course goals, task type, and the student's stage of ability,''} and P5 specified in Wave~2: \textit{``For instance, AI is still restricted in basic skills training or core competency assessment, but it's fine to use for brainstorming, language editing, or debugging code.''}
To make these divisions of labor auditable, all 12 instructors paired differentiated permissions with disclosure and process documentation.
Whereas coursework draft requests by P5--P8 in Wave~1 had functioned as authorship verification, middle-stage process records served as coordination of AI uses and attributions of student contributions.
In Wave~3, P1 required students to specify \textit{``what AI tool they used, at which stage they used it, and what kind of questions they asked,''} while P11 asked students to document \textit{``which content was AI-assisted, and how they verified, revised, and integrated the generated results.''}
Instructors treated these accounts as credible evidence that students had actively evaluated and shaped model outputs.

Alongside rule-setting, P5, P11, and P13 integrated responsible AI use into their teaching objectives (P13, Wave~3: \textit{``I began incorporating AI use itself into my teaching goals. I think faculty should help students develop habits of responsible AI use''}).
A wave earlier, P11 had articulated the evaluative competencies instructors expected students to practice:
\begin{quote}
``Faculty might not only tell students what behavior is allowed, but actively teach them how to ask effective questions, verify generated content, identify hallucination and bias, protect privacy, cite or disclose AI use, and judge when they should not rely on AI at all.''
\end{quote}

Five instructors (P5, P10, P11, P13, and P16) also opened explicit conversations with students about human scholarly contributions alongside AI, with P16 describing similar inquiries in Wave~3:
\begin{quote}
``Honestly, in the AI era, how not to lose the value of being a scholar, I don't have an answer to that question either, but I hope to explore it together with my students, to discover AI's possible limitations, or, you could say, what is irreplaceable about being human.''
\end{quote}

In short, middle-stage accommodation rested on a conditional bargain: instructors relaxed prohibitions because tiered permissions, disclosures, and process logs appeared to make AI participation legible while preserving students' responsibility for verifying, critiquing, and integrating model outputs.

\subsubsection{Late Stage: Breakdown of Accountability Under Delegated Oversight}
By Wave~4, all 12 instructors in the recurring trajectory retreated from their middle-stage optimism and expressed renewed concern.
P16 described \textit{``a more discouraged attitude toward AI recently,''} P4 stated, \textit{``I think my view of AI this year is more negative than last year, mainly because I've found some quite serious problems,''} and P6 declared bluntly, \textit{``I'm taking back what I said last time. I still think we should be cautious about AI.''} This reversal centered on what P1 called \textit{``the withdrawal of student cognition''} behind polished, policy-compliant submissions:
\begin{quote}
``It's hard for me to say this, but I think 2025 to 2026 was a really, really critical year, a huge turning point. From what I've observed this year, my students have all learned how to use AI to produce the most cost-efficient, most requirement-compliant, soul-less text, and that's really discouraging to me.''
\end{quote}

Across all 12 cases, instructors observed students orchestrating AI agents to  produce competent-looking coursework with minimal intellectual investment.
P21 likened this mode of coursework production to automated management:
\begin{quote}
``I feel like my students have turned into entrepreneurs. They're standing there cracking the whip at AI, but their own minds are completely empty. They're not pursuing excellence either. They're like a mature, running, emotionless system that just produces ton after ton of emotionless, correct nonsense for me.''
\end{quote}

Crucially, the very evaluative steps instructors had relied on as evidence of student judgment---verifying citations, diagnosing weaknesses, and revising drafts---were now being delegated across multiple AI models.
P11's trajectory captures how middle-stage governance expectations unraveled: after proposing in Wave~2 to teach output verification and requiring verification logs in Wave~3, P11 questioned by Wave~4 whether course rules can still regulate students' cognitive engagement: \textit{``There's really nothing to be done anymore. I'm out of ideas. If students are determined to keep doing this, I genuinely can't stop them.''}
P16's Wave~4 account shows concretely why verification and revision histories lost their evidentiary value once models audited one another:
\begin{quote}
``I feel like my students are all really clever. You know what they do now? I give them a writing assignment, and they first have ChatGPT, DeepSeek, and Claude find relevant literature reviews, then gather it all together, open a new window, and have GPT compile a combined version, then open another new window and have ChatGPT, DeepSeek, and Claude each check for hallucinated citations or inappropriate or insufficient citations, then compile all the issues and hand them back to GPT to fix, and once that's done, run through the whole process again. That's how a short literature review ends up getting finished. You can see the students are zero percent intellectually involved throughout the whole process, but it's hard to say the resulting work has any serious errors.''
\end{quote}

Even though the submitted literature review contained few noticeable errors, P16 concluded that students had exercised virtually no independent disciplinary judgment.
Confronted with accurate yet unreflective artifacts, P6 explicitly prioritized visible human struggle over technical polish:
\begin{quote}
``I would honestly rather my students hand in work full of AI-hallucinated citations. I just want them to actually use their own minds, instead of producing garbage for me.''
\end{quote}

Across all 12 cases, Wave~4 thus exposed a breakdown in the evidentiary force of middle-stage accountability artifacts: once students delegated verification, critique, and revision across multiple models, compliant disclosures and error-free submissions no longer assured instructors that independent disciplinary judgment had occurred.

\subsection{Convergence and Stability in Divergent Trajectories}
\label{sec:findings-divergent}
The six remaining complete cases clarify both how renewed concerns emerged independently of early resistance and why certain disciplinary commitments prevented instructors from relaxing restrictions in the first place.

% The remaining six complete cases clarify both how renewed concerns emerged from different starting points and why some faculty never relaxed their boundaries.
The three instructors who supported student GenAI use from Wave~1 (P3, P14, and P15) initially treated AI as a productive academic tool to be embraced.
In Wave~1, P3 stated, \textit{``Broadly speaking, I believe that students using AI to complete their work definitely brings more benefit than risk.''}
P14's advocacy grew even stronger across the first three waves---moving from \textit{``Overall I support my students using AI''} in Wave~1, to \textit{``We need to treat AI correctly. It's a good tool, not something to oppose meaninglessly or to vent emotions about''} in Wave~2, and challenging opposition in Wave~3: \textit{``In this era, opposing student use of AI, what's really the difference from opposing workers using the steam engine in 1800? Is there any value in that?''}
Yet by Wave~4, all three voiced concerns converging with the 12-participant trajectory, observing that student workflows had grown rigid (P3) and concealed actual comprehension.
Even among faculty who had championed AI integration from the start, delegating evaluation and revision across models eroded confidence in what coursework revealed about student understanding.
P15 described students orchestrating multiple models to interpret, draft, grade, and iteratively revise an assignment while erasing their interaction traces:
\begin{quote}
``What makes me really angry is that I feel my students genuinely don't understand anything at all. You know what's most extreme? They use DeepSeek to read the assignment I gave them, use ChatGPT to complete the assignment point by point, use Claude to write the related work and discussion, stitch the generated content together, clear all the conversation windows, then have every one of those AIs grade the assignment, and if there are problems they have the AI revise it, revising until every AI approves. You see, they've only categorized and broken down the work; throughout the whole process they are, in effect, zero percent involved. This makes me deeply concerned about AI's effect on our students.''
\end{quote}

By contrast, P2 and P9 maintained stable restrictions across all four waves, grounding their governance boundaries in medical accountability and the consequences of clinical error.
In Wave~1, P2 remarked, \textit{``Medical students messing around with AI, do you think old Hippocrates would approve? I don't care about other majors, but medical students are not allowed to use AI,''} adding in Wave~2 that \textit{``It's still quite funny for medical students to use AI.''}
Although P2's tone moderated slightly by Wave~3---\textit{``This year I've observed a lot of my students using AI. My attitude is basically the same as last year, though perhaps a bit gentler, but I have a clear line''}---the underlying boundary held in Wave~4: \textit{``I personally feel I'm not as rigid as I was a few years ago, but what I hold to, the baseline for medical students, hasn't changed.''}

Finally, P19 consistently dismissed GenAI's relevance to philosophical inquiry across all four waves, asking in Wave~1, \textit{``Ha, what is AI even. Can it really be used to understand our philosophy?''}, asserting in Wave~3, \textit{``Only students who understand nothing at all, who have not a single thought in their heads, would use AI in place of their own thinking,''} and reiterating in Wave~4, \textit{``What I say hasn't changed at all from previous years. What is AI even.''}

Taken together, these divergent trajectories show that classroom governance hinged less on instructors' initial enthusiasm or skepticism toward technology than on whether coursework preserved verifiable disciplinary reasoning: P2, P9, and P19 never loosened restrictions because they treated unassisted mastery as non-negotiable in medicine and philosophy, whereas early adopters (P3, P14, P15) converged with the dominant group once multi-model oversight obscured student understanding.

\section{Discussion}

\begin{figure}[t]
  \centering
\includegraphics[width=0.8\linewidth]{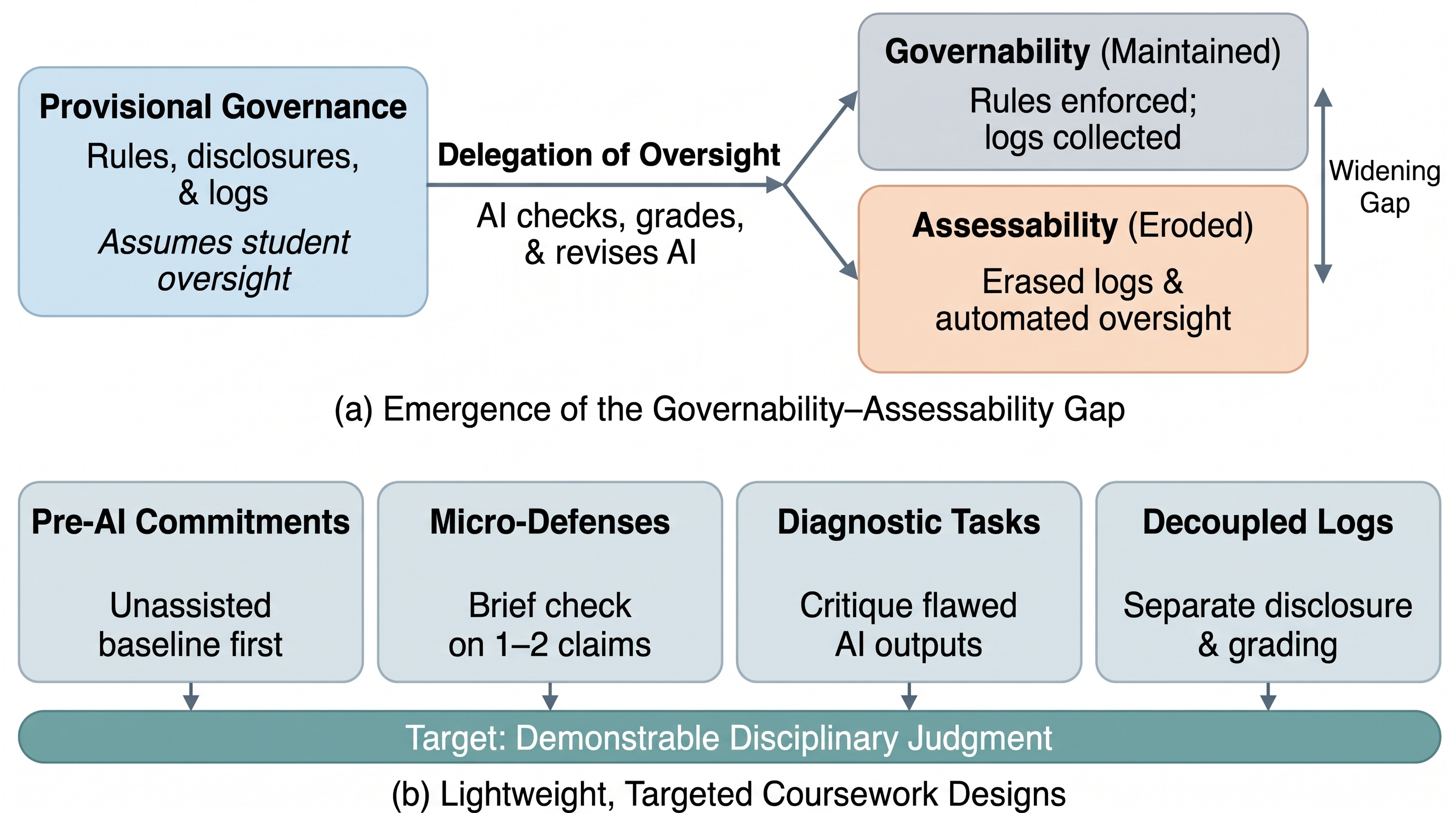}
  \caption{Conceptual model of the governability--assessability gap and design directions for lightweight, targeted coursework. (a) Multi-model delegation of oversight breaks the conditional assumptions of provisional governance, causing procedural governability and pedagogical assessability to diverge. (b) Four lightweight, targeted coursework mechanisms designed to elicit observable disciplinary judgment without escalating into intrusive classroom surveillance.}
  \label{fig:framework}
\end{figure}

Across four annual waves, classroom rules that initially reconciled generative AI with university coursework lost their evidentiary force once students delegated evaluation and revision across models.
Below, we theorize this breakdown through \emph{provisional governance}, \emph{delegation of oversight}, and the \emph{governability--assessability gap}, then outline lightweight, targeted coursework designs and study limitations (summarized in Figure~\ref{fig:framework}).

% A course rule can establish whether a student was permitted to use GenAI to draft or revise an assignment, yet grading that assignment requires a distinct judgment about what the student understands and can do independently. Across four interview waves, faculty initially bridged these two demands through differentiated permissions, disclosure, and process documentation, expecting visibility into AI use to clarify student contributions. That expectation broke down when faculty encountered multi-model workflows in which AI systems not only generated text but also checked citations, critiqued drafts, and iteratively revised outputs. To explain why arrangements that once appeared workable lost their evidentiary force, we examine how \textit{provisional governance} and the \textit{delegation of oversight} produce a widening \textit{governability--assessability gap}.

% \subsection{From Adoption to Provisional Governance}
\subsection{Provisional Governance and the Fragility of Articulation Work}
\label{sec:disc-provisional}

Our longitudinal findings demonstrate that instructor accommodation of GenAI is rarely a stable settlement.
Prior research shows how educators move beyond blanket bans toward combinations of permissions, penalties, trust, and disclosure to manage student AI use~\cite{adnin2025undisclosed}, while technology appropriation research shows that technology practices can stabilize on temporary plateaus before new discrepancies reopen negotiation~\cite{mendoza2007plateaus, mendoza2010software, tyre1994windows, sun2012revisions}.
Because general-purpose GenAI spans ideation, drafting, debugging, verification, and critique~\cite{balayn2026framework}, the division of cognitive labor between students and AI shifts continuously beneath static course syllabi.

% Our longitudinal findings demonstrate that faculty accommodation of GenAI is rarely a one-time settlement. Prior work shows that educators often move away from blanket bans toward combinations of rules, penalties, trust, and disclosure to manage GenAI use \cite{adnin2025undisclosed}, while appropriation research highlights how technology practices can stabilize on temporary plateaus before discrepancies reopen negotiation \cite{mendoza2007plateaus,mendoza2010software,tyre1994windows,sun2012revisions}. Because general-purpose GenAI spans multiple tasks and stages of work \cite{balayn2026framework}, the division of cognitive labor between students and AI shifts continuously beneath static course policies.

We conceptualize our participants' middle-stage arrangements as \emph{provisional governance}: course rules and accountability artifacts that initially appeared workable because they rested on conditional assumptions about how students worked with AI.
Viewed through CSCW's lens of articulation work~\cite{schmidt1992taking}, Waves~2 and 3 saw instructors build shared governance policies---tiered task permissions, disclosure forms, and process explanations---designed to make acceptable AI assistance legible.
Those arrangements held so long as instructors believed students used AI for bounded support (such as brainstorming, language editing, or debugging) while retaining ownership of core disciplinary reasoning.
By Wave~4, as students orchestrated multiple AI models to generate, critique, and revise entire assignments, the distinction between acceptable and unacceptable AI assistance  became harder to identify.
Consistent with practice-based and multilevel accounts of technology in use~\cite{orlikowski2000practice,burtonjones2007multilevel}, instructors' understanding of student workflows shifted when written course policies remained unchanged: instructors could still enforce disclosure rules procedurally while no longer trusting what such compliance revealed about student learning.

% We term these mid-study arrangements \textit{provisional governance} because faculty's confidence in course rules rested on conditional assumptions about how students worked with AI. During Waves 2 and 3, task-based permissions, disclosure statements, and process explanations made AI participation feel manageable because faculty assumed students were using AI for bounded support---such as brainstorming, language editing, or debugging---while retaining responsibility for core disciplinary reasoning. By Wave 4, when faculty observed students chaining multiple models to generate, critique, and revise entire submissions, rules distinguishing acceptable assistance from substitution became far harder to interpret. Consistent with practice-based and multilevel accounts of technology in use \cite{orlikowski2000practice,burtonjones2007multilevel}, faculty's understanding of student workflows shifted even when formal syllabus rules remained unchanged. Crucially, a rule could remain procedurally enforceable while losing its pedagogical value: faculty could still collect disclosure forms, yet no longer trust what compliance revealed about learning.
Our divergent trajectories clarify what anchored these governance boundaries.
Medical instructors P2 and P9 sustained strict prohibitions across all four years because clinical accountability treats unassisted mastery as non-negotiable where errors carry severe consequences.
Conversely, early supporters P3, P14, and P15 converged with the 12-participant trajectory in Wave~4 once multi-model workflows obscured student comprehension.
Across differing disciplinary starting points, instructors reconsidered governance boundaries whenever evolving student workflows compromised their ability to verify independent competence.
For CSCW, this underscores that governing AI-mediated coursework is not a one-time policy choice, but ongoing interpretive articulation work in which instructors repeatedly recalibrate which activities may be delegated and which must remain unassisted to preserve coursework as credible evidence of learning.

% The divergent trajectories clarify what anchored these governance boundaries. Medical faculty P2 and P9 maintained strict prohibitions across all four waves because future clinical practice requires unassisted mastery where errors carry severe consequences. Conversely, early adopters P3, P14, and P15 converged with the 12-participant trajectory in Wave 4 once multi-model workflows obscured student comprehension. Across different starting points, faculty reconsidered governance boundaries whenever evolving delegation practices undermined their ability to verify independent competence. For CSCW, this underscores that governing AI-assisted coursework is an ongoing interpretive accomplishment in which instructors repeatedly recalibrate which activities students may delegate and which must remain unassisted to serve as credible evidence of learning.

% \subsection{When Oversight Itself Becomes Delegable}
\subsection{Delegation of Oversight: When AI Evaluates AI}
\label{sec:disc-oversight}
In Wave~4, P16 described students orchestrating multiple models to assemble literature reviews, cross-check citations, and iteratively repair weaknesses, while P15 observed students prompting several models to grade and revise assembled drafts until every model approved.
We theorize this shift as the \emph{delegation of oversight}: evaluative and regulatory tasks that instructors had expected students to perform---monitoring accuracy, diagnosing conceptual flaws, and deciding how to revise---were themselves handed off to AI systems.

% In Wave 4, P16 described students orchestrating multiple models to compile literature reviews, cross-check citations, and iteratively repair flaws, while P15 described students having multiple models grade and revise assembled drafts until all models approved. We conceptualize this shift as the \textit{delegation of oversight}: evaluative and regulatory activities that faculty had expected students to perform---monitoring outputs, diagnosing weaknesses, and deciding on revisions---were themselves handed off to AI systems.

Human--AI collaboration research highlights that GenAI shifts human effort from direct execution toward metacognitive supervision, including goal setting, output verification, and calibrated reliance~\cite{lee2025impact, tankelevitch2024metacognitive, xu2025productive}.
Yet CSCW and HCI decision-making studies consistently show that human oversight is fragile: model explanations can amplify deference to flawed advice~\cite{bansal2021whole}, people trade verification effort against perceived task cost~\cite{vasconcelos2023overreliance}, and explicit cognitive forcing is often required to elicit independent judgment~\cite{buccinca2021trust}.
Our findings extend this literature to higher education by revealing a further boundary shift: rather than merely accepting a single model's output uncritically, students bypassed the cognitive cost of human verification by outsourcing critique and quality control to secondary models.

% Human--AI collaboration research indicates that GenAI redistributes cognitive effort from direct execution toward metacognitive supervision, including prompting, verifying information, and integrating outputs \cite{xu2025productive,tankelevitch2024metacognitive,lee2025impact}. At the same time, decision-making studies show that human oversight is costly and prone to overreliance when users defer to model explanations or avoid verification effort \cite{bansal2021whole,buccinca2021trust,vasconcelos2023overreliance}. Our findings extend this literature to educational settings by showing that learners may bypass the effort of verification altogether by delegating critique to peer or secondary models.

From a pedagogical perspective, delegating oversight directly undermines the cultivation and assessment of \emph{evaluative judgment}---students' capacity to appraise work against disciplinary standards~\cite{sadler1989formative,tai2018evaluative}.
While breaking down tasks, crafting prompts, and coordinating multiple models involve technical orchestration skills, assessment validity hinges on whether those actions demonstrate the specific disciplinary judgment an assignment targets \cite{bearman2024evaluative}.
As Song et al.~\cite{song2026goodfences} show among self-directed learners, delegation involves ongoing trade-offs between task efficiency and the unassisted struggle required to build competence.
In graded coursework, however, students optimizing for polished, rubric-compliant deliverables may delegate precisely the evaluative steps instructors treat as core learning evidence.
Whereas P5 accepted AI for debugging or copy-editing when conceptual design remained with the student, delegating citation verification and argument critique in P16's literature review displaced the very disciplinary judgment the assignment was meant to develop.

% From an educational standpoint, delegating oversight directly threatens the development and assessment of \textit{evaluative judgment}---students' capacity to judge the quality of work against disciplinary standards \cite{sadler1989formative,tai2018evaluative}. While breaking down tasks, crafting prompts, and coordinating multiple models involve technical orchestration skills, assessment validity hinges on whether those actions demonstrate the specific disciplinary judgment an assignment targets \cite{bearman2024evaluative}. As Song et al. \cite{song2026goodfences} observe among self-directed learners, delegation decisions involve trade-offs between efficiency and the independence needed to build competence. In coursework, however, students optimizing for polished, compliant outputs may delegate precisely the evaluative steps that instructors treat as core learning activities. For example, whereas P5 accepted AI for debugging or language polishing when conceptual reasoning remained the focus, delegating citation verification or argument critique in a literature review displaced the very judgment the assignment was meant to assess.

% \subsection{The Governability--Assessability Gap}
\subsection{The Governability--Assessability Gap in Educational Data Work}
\label{sec:disc-gap}

The \emph{governability--assessability gap} captures the widening divergence between instructors' perceived ability to regulate student AI use and their confidence in assessing student competence.
\emph{Governability} refers to setting boundaries upon AI use and holding students accountable through rules, disclosures, and process logs.
\emph{Assessability} refers to whether submitted artifacts and accompanying records justify valid inferences about the competencies an assignment is designed to evaluate~\cite{kane2013validating,messick1995validity}.
Separating these two dimensions reinforces calls for educators to prioritize credible evidence of learning over rule formulation or misconduct detection~\cite{dawson2024validity,swiecki2022assessment}.
Figure~\ref{fig:framework}a illustrates how provisional governance and delegated oversight interact to widen this gap.

% The \textit{governability--assessability gap} captures the divergence between instructors' perceived ability to regulate student AI use and their confidence in assessing student competence. \textit{Governability} refers to setting boundaries on AI use and holding students accountable through rules, disclosures, and records. \textit{Assessability} refers to whether submitted artifacts and process accounts justify valid inferences about the specific competencies an assignment is designed to measure \cite{kane2013validating,messick1995validity}. This distinction reinforces calls in assessment scholarship to prioritize valid evidence of learning rather than relying solely on rule enforcement or misconduct detection \cite{dawson2024validity,swiecki2022assessment}.

Faculty accounts point to two distinct mechanisms driving this gap.
First, \emph{procedural opacity} arises when students conceal AI participation or erase interaction histories---as in P15's account of students clearing conversation windows across models---echoing prior findings on strategic nondisclosure and hidden LLM use~\cite{adnin2025undisclosed, zhang2025secret}.
Second, and more fundamentally, \emph{evidentiary uncertainty} persists even when workflows are visible and formally disclosed.
Extending Lu et al.'s CSCW account of classroom \emph{data work}~\cite{lu2021datawork}, reading digital records of coursework is never purely mechanical; it requires pedagogical interpretation linking activity traces to human intent and understanding.
Knowing from a disclosure statement or revision log that a draft underwent multiple rounds of critique and editing does not establish whether the student or a secondary AI model diagnosed the flaw and applied disciplinary criteria.
Consequently, increasing procedural transparency alone cannot close the gap when the documented oversight was itself automated.

% Faculty accounts highlight two distinct mechanisms behind this gap. First, \textit{procedural opacity} occurs when students conceal AI involvement or erase interaction histories, as in P15's account of students clearing conversation windows across models. Second, and more fundamentally, \textit{evidentiary uncertainty} persists even when workflows are visible or disclosed. Interpreting activity logs in educational settings requires pedagogical context \cite{lu2021datawork}: knowing that a draft underwent multiple rounds of critique and revision does not establish whether the student or an AI model recognized the flaw and applied disciplinary criteria. Thus, while missing records exacerbate uncertainty, greater procedural transparency alone cannot close the gap if the documented oversight was itself automated.

Across the four waves, instructors' central evaluative question shifted as successive proxies lost diagnostic power (Figure~\ref{fig:trajectories}b).
In Wave~1, concerns of \emph{``Who produced this work?''} drove blanket bans, stylistic scrutiny, and reliance on AI-text detectors---tools known to suffer from uneven reliability and vulnerability to paraphrasing~\cite{weberwulff2023detection} that cannot establish student understanding even when detection succeeds.
In Waves~2 and 3, the question \emph{``How was this work produced?''} motivated disclosure statements and revision histories.
By Wave~4, as multi-model workflows eliminated telltale errors such as fabricated citations or disjointed prose, instructors confronted a deeper question: \emph{``What does this process show that the student knows or can do?''}
Controlled learning studies help explain why this gap carries high pedagogical stakes: unrestricted GenAI access can boost immediate task performance while impairing subsequent unassisted performance~\cite{bastani2025generative}, and novices can complete complex tasks with AI while retaining fundamental conceptual gaps~\cite{prather2024widening}.
Our longitudinal findings show how this divergence becomes a dilemma for educators: when students follow disclosure rules and claim epistemic ownership~\cite{ali2026assessment,ebrahimzadeh2026coauthorship}, the more polished and well-structured a submission is, the less confident instructors are in accepting it as credible evidence of independent disciplinary mastery.

% Across the four waves, faculty's primary evaluative questions shifted as earlier proxies broke down. In Wave 1, concerns over \textit{``Who produced this work?''} drove bans, stylistic monitoring, and reliance on AI-text detectors---tools known to suffer from uneven accuracy and vulnerability to paraphrasing \cite{weberwulff2023detection}, and which cannot establish what a student knows even when detection succeeds. In Waves 2 and 3, \textit{``How was this work produced?''} motivated disclosure rules and revision logs. By Wave 4, as models eliminated obvious hallmarks of uncritical AI use such as fabricated citations or incoherent prose, faculty confronted a deeper question: \textit{``What does this process show that the student knows or can do?''}

% Controlled learning studies help explain why this gap carries high stakes for instruction: unrestricted GenAI access can boost immediate task performance while impairing subsequent unassisted performance \cite{bastani2025generative}, and novices can complete complex tasks with AI while retaining underlying conceptual gaps \cite{prather2024widening}. Our longitudinal interviews reveal how this divergence becomes an acute assessment dilemma for faculty over time. Even when students follow disclosure rules and claim \textit{epistemic ownership} over polished submissions \cite{ali2026assessment,ebrahimzadeh2026coauthorship}, instructors lack a reliable basis for inferring independent disciplinary mastery from workflow traces alone.

% \subsection{Designing for Demonstrable Learning, Not Merely Traceable AI Use}
\subsection{Designing Lightweight, Targeted Coursework for Demonstrable Judgment}
\label{sec:disc-design}
Closing the governability--assessability gap requires shifting educational platforms and assignment workflows from merely documenting tool usage toward \emph{lightweight, targeted coursework} that elicits observable disciplinary judgment.
Prior educational systems demonstrate how structured constraints can protect active reasoning: CodeAid, for example, offered conceptual explanations and pseudocode while withholding complete solutions so learners remained engaged in problem solving~\cite{kazemitabaar2024codeaid}, consistent with experimental evidence that scaffolded guidance supports learning better than unrestricted answer generation~\cite{bastani2025generative}.
Yet our Wave~4 findings expose a critical constraint for CSCW and courseware design: open-ended retrospective explanations---such as asking students to submit written reflections justifying their edits---can themselves be generated and refined by models.
Rather than escalating toward intrusive activity logging, instructors and learning platforms can embed four lightweight, targeted mechanisms into coursework workflows (Figure~\ref{fig:framework}b):

% Closing the governability--assessability gap requires shifting educational AI and courseware design from merely documenting AI usage toward eliciting demonstrable disciplinary judgment. Prior systems illustrate how pedagogical constraints can preserve student agency: for instance, CodeAid provided conceptual explanations and pseudocode while withholding complete code solutions so students remained actively engaged in problem solving \cite{kazemitabaar2024codeaid}, aligning with experimental evidence that guided tutoring scaffolds learning better than unrestricted answer generation \cite{bastani2025generative}. Building on these insights, CSCW systems for AI-assisted coursework should distinguish between logging tool orchestration and capturing moments of human judgment.

\begin{itemize}
\item \textit{Pre-AI Commitment Scaffolds.}
Drawing on CSCW work on cognitive forcing functions~\cite{buccinca2021trust}, courseware and assignment templates can elicit a brief, time-stamped initial commitment---such as a preliminary hypothesis, problem decomposition, or shortlist of core sources---before students consult GenAI for drafting or expansion.
Capturing a short unassisted baseline makes subsequent conceptual shifts legible to both student and instructor without requiring blanket bans on downstream AI assistance.

\item \textit{Artifact-Anchored Micro-Defenses.}
To verify epistemic ownership~\cite{ebrahimzadeh2026coauthorship} without overburdening grading, learning platforms can sample one or two pivotal elements from a submitted artifact and prompt a brief synchronous or constrained response.
Returning to P16's literature review scenario, a disclosure form can record which models assisted with search or formatting, while a targeted two-minute follow-up---in class, orally, or within a constrained LMS prompt---can select a specific claim from the student's draft and ask the student to compare two candidate sources and justify which better supports the argument under disciplinary standards.

    \item 
\textit{Diagnostic and Model-Adjudication Tasks.}
Where courses allow AI assistance or explicitly teach responsible AI orchestration, lightweight coursework can turn evaluative judgment~\cite{bearman2024evaluative, tai2018evaluative} directly into the graded deliverable.
Instructors can provide an intentionally flawed model output or two conflicting model responses and ask students to identify subtle disciplinary errors, justify trade-offs, or resolve disagreements across models---shifting assessment from polished production to verifiable critique.

\item \textit{Decoupling Traceability Logs from Core Assessment.}
Echoing CSCW insights on classroom data work~\cite{lu2021datawork} and learner delegation trade-offs~\cite{song2026goodfences}, courseware should explicitly separate routine disclosure artifacts from competence assessment.
Exhaustive prompt logging and continuous monitoring impose heavy time costs on faculty and risk turning instructor--student relationships into adversarial surveillance, while disproportionately penalizing students who rely on AI for legitimate peripheral support such as language polishing or accessibility accommodations~\cite{song2026goodfences} or who face uneven tool access (as P16 noted in Wave~1).
Concentrating lightweight, targeted checkpoints strictly on decisions central to a course's learning goals preserves space for flexible peripheral delegation while keeping assessment overhead manageable.
\end{itemize}
Ultimately, designing socio-technical workflows for AI-assisted higher education requires evaluating not only how efficiently students and models coordinate to produce accurate outputs, but whether the coursework structure preserves clear, lightweight opportunities for students to demonstrate---and instructors to verify---independent disciplinary judgment.

\subsection{Limitations and Future Work}
\label{sec:disc-limitations}

This study examines how university faculty in mainland China interpreted student GenAI use and adapted course governance across four annual waves from October 2023 to October 2026.
Three limitations bound our findings and point toward future research.
First, because our dataset centers on faculty interviews, it captures one side of instructor--student coordination---instructors' perceptions, accountability struggles, and governance decisions---rather than direct observations of student workflows or objective measures of learning outcomes.
Second, conducting annual interviews each October captures overarching year-to-year shifts rather than fine-grained transitions within academic terms, during which model capabilities, institutional guidelines, and instructor familiarity co-evolved concurrently.
Third, our sample reflects higher-education institutions in mainland China, where rapid parity between domestic and international models and local institutional norms may shape adoption timelines differently from other educational systems.
Future CSCW research should pair longitudinal faculty accounts with student perspectives, real-world interaction artifacts, classroom observations, and delayed unassisted transfer assessments to connect instructors' evidentiary judgments with empirical measures of student competence across diverse disciplinary and institutional contexts.

% This study examines how university faculty in mainland China interpreted student GenAI use and revised their course governance across four annual interview waves from 2023 to 2026. Because our dataset centers on faculty accounts, it captures instructors' evolving perceptions, pedagogical reasoning, and governance decisions rather than direct measurements of student workflows or learning outcomes. Furthermore, annual interviews provide an overarching view of year-to-year shifts rather than fine-grained timing between waves, during which model capabilities, institutional guidelines, and faculty familiarity evolved concurrently. Future research should pair longitudinal faculty interviews with student perspectives, interaction logs, classroom observations, and delayed unassisted performance assessments to connect instructors' evidentiary judgments with empirical measures of student learning across diverse institutional and disciplinary contexts.

\section{Conclusion}

Tracing the same university instructors across four annual waves from October 2023 to October 2026 shows why governance rules that initially reconcile generative AI with coursework can lose their evidentiary force over time.
When faculty moved from blanket bans to selective accommodation, tiered permissions, disclosure statements, and process logs established a form of \emph{provisional governance} grounded in the assumption that students would still verify, critique, and refine model outputs themselves.
As students increasingly practiced \emph{delegation of oversight}---chaining multiple AI models to cross-check citations, grade drafts, and iteratively repair weaknesses---polished, rule-compliant submissions ceased to assure instructors of independent disciplinary reasoning.
This longitudinal breakdown exposes a widening \emph{governability--assessability gap}: classroom rules and activity records can render AI use traceable without supplying a valid basis to infer student competence.
For CSCW and educational technology design, closing this gap requires moving beyond documenting tool orchestration toward designing lightweight, targeted coursework---combining pre-AI commitments, artifact-anchored micro-defenses, and diagnostic critique tasks---that preserves clear opportunities for students to exercise and demonstrate independent disciplinary judgment.

% \section{Conclusion}

% Tracing the same university faculty across four annual waves from 2023 to 2026 demonstrates why governance arrangements that initially reconcile generative AI with coursework can lose their evidentiary value over time. When faculty shifted from blanket bans to selective accommodation, differentiated permissions and process disclosures offered a form of \textit{provisional governance} grounded in the expectation that students would still verify, evaluate, and refine model outputs themselves. As students increasingly practiced \textit{delegation of oversight}---coordinating multiple models to cross-check citations, grade drafts, and iteratively repair flaws---polished, rule-compliant submissions no longer assured instructors of independent disciplinary reasoning. This trajectory exposes a fundamental \textit{governability--assessability gap}: course rules and activity logs can make AI use visible and accountable without providing a valid basis to infer student competence. For CSCW and educational technology design, closing this gap requires moving beyond tracing how AI was used to designing targeted checkpoints where students must actively exercise and defend the disciplinary judgments that assignments are meant to develop.

%%
%% Bibliography
\bibliographystyle{ACM-Reference-Format}
\bibliography{genAI}

%%
%% Appendices
\appendix

\section{Semi-Structured Interview Outline}
\label{app:interview-outline}
All interviews were conducted in Chinese using the semi-structured outline below, which was translated into English.
Core questions were asked across waves (with Section~\ref{app:change} added in Waves~2--4), and interviewers selectively drew on follow-up probes based on participants' responses.

\subsection{Current State of AI Use}
\noindent\textbf{Core question:} How have you recently observed students using generative AI to complete their coursework or academic work?

\noindent\textbf{Follow-up questions:}
\begin{itemize}
  \item Which AI tools do they mainly use?
  \item What tasks or stages are they typically used for?
  \item How do students generally incorporate AI into completing a task?
  \item Is there a recent example that made a strong impression on you?
  \item How does use differ across students?
  \item How did you come to learn about these patterns of use?
  \item Compared with before, has the frequency, manner, or fluency of student AI use changed?
  \item Have any new, previously uncommon uses emerged?
\end{itemize}

% Follow up: Which AI tools do they mainly use? What tasks or stages are they typically used for? How do students generally incorporate AI into completing a task? Is there a recent example that made a strong impression on you? How does use differ across students? How did you come to learn about these patterns of use? Compared with before, has the frequency, manner, or fluency of student AI use changed? Have any new, previously uncommon uses emerged?

\subsection{Overall Attitude Toward AI}
\noindent\textbf{Core question:} What is your current view of students using generative AI in their learning and coursework?

\noindent\textbf{Follow-up questions:}
\begin{itemize}
  \item How would you evaluate this phenomenon overall?
  \item Why do you hold this attitude? What has led you to this view?
  \item What effects do you think it might have on students?
  \item Are there uses you approve of? Are there uses you disapprove of?
  \item What do you mainly consider when judging whether a use of AI is appropriate?
  \item Should this differ across courses, tasks, or students, and why?
  \item Are there cases that are difficult even for you to judge?
\end{itemize}
% Follow up: How would you evaluate this phenomenon overall? Why do you hold this attitude? What has led you to this view? What effects do you think it might have on students? Are there uses you approve of? Are there uses you disapprove of? What do you mainly consider when judging whether a use of AI is appropriate? Should this differ across courses, tasks, or students, and why? Are there cases that are difficult even for you to judge?

\subsection{Effects on Student Learning}
\noindent\textbf{Core question:} Based on your observations, what effects has generative AI had on students' learning process?

\noindent\textbf{Follow-up questions:}
\begin{itemize}
  \item Has the way students work (for example reading, writing, programming, problem solving) changed?
  \item Has how they invest their time and effort changed?
  \item Do you think AI has affected students' understanding and mastery of knowledge?
  \item Has it affected their ability to complete tasks independently?
  \item How do you now judge whether a student has genuinely understood the material?
  \item To what extent can a student's final submission still reflect their own ability?
  \item Are there specific students, courses, or assignments that illustrate these changes?
  \item Are these effects consistent with what you had previously expected?
\end{itemize}

% Based on your observations, what effects has generative AI had on students' learning process?

% Follow up: Has the way students work (for example reading, writing, programming, problem solving) changed? Has how they invest their time and effort changed? Do you think AI has affected students' understanding and mastery of knowledge? Has it affected their ability to complete tasks independently? How do you now judge whether a student has genuinely understood the material? To what extent can a student's final submission still reflect their own ability? Are there specific students, courses, or assignments that illustrate these changes? Are these effects consistent with what you had previously expected?

\subsection{Teaching and Governance Practices}
\noindent\textbf{Core question:} How do you currently handle student use of generative AI in your courses?
\noindent\textbf{Follow-up questions:}
\begin{itemize}
  \item Do you currently have explicit rules, restrictions, or requirements?
  \item Under what circumstances is use permitted, and under what circumstances is it not?
  \item How was this boundary determined?
  \item Are students required to disclose how they used AI?
  \item How do you currently evaluate student work that involved AI?
  \item Have you changed assignments, exams, in class activities, or evaluation methods?
  \item How do you typically handle AI use you consider inappropriate?
  \item How effective have these measures actually been?
  \item Have you tried and later abandoned any approach that did not work well?
  \item What problems remain unresolved for you?
\end{itemize}

% Follow up: Do you currently have explicit rules, restrictions, or requirements? Under what circumstances is use permitted, and under what circumstances is it not? How was this boundary determined? Are students required to disclose how they used AI? How do you currently evaluate student work that involved AI? Have you changed assignments, exams, in class activities, or evaluation methods? How do you typically handle AI use you consider inappropriate? How effective have these measures actually been? Have you tried and later abandoned any approach that did not work well? What problems remain unresolved for you?

% \subsection{Change Over Time (not asked in Wave 1)}

\subsection{Change Over Time (Not Asked in Wave~1)}
\label{app:change}
\noindent\textbf{Core question:} Compared with our last interview, has your view of and approach to student generative AI use changed?

\noindent\textbf{Follow-up questions:}
\begin{itemize}
  \item Which views have changed? Which have stayed the same?
  \item What are you now more, or less, concerned about than before?
  \item Have uses you previously found acceptable become unacceptable, or the reverse?
  \item Have your course rules or teaching methods changed?
  \item What do you think brought about these changes?
  \item Did the change happen gradually, or was it triggered by specific events?
  \item Has any change in how students use AI affected you?
  \item Has your own experience with AI affected you?
  \item Looking back at our previous interview, which judgments would you now reconsider, and why?
\end{itemize}
% Follow up: Which views have changed? Which have stayed the same? What are you now more, or less, concerned about than before? Have uses you previously found acceptable become unacceptable, or the reverse? Have your course rules or teaching methods changed? What do you think brought about these changes? Did the change happen gradually, or was it triggered by specific events? Has any change in how students use AI affected you? Has your own experience with AI affected you? Looking back at our previous interview, which judgments would you now reconsider, and why?

% \subsection{The Future of AI}
% Regarding the future relationship between generative AI and student learning, what are you most concerned about now?
\subsection{The Future of AI}
\noindent\textbf{Core question:} Regarding the future relationship between generative AI and student learning, what are you most concerned about now?

\noindent\textbf{Follow-up questions:}
\begin{itemize}
  \item Do you want your students to use AI?
  \item How do you think student AI use might change going forward?
  \item How would you like students to use it?
  \item Which abilities should students still be expected to master themselves?
  \item What role should faculty play?
  \item How do you think existing courses, assignments, or evaluation methods still need to change?
  \item Are there problems you do not yet know how to solve?
  \item If you continue observing student AI use in the future, what would you most want to pay attention to?
\end{itemize}

% Follow up: Do you want your students to use AI? How do you think student AI use might change going forward? How would you like students to use it? Which abilities should students still be expected to master themselves? What role should faculty play? How do you think existing courses, assignments, or evaluation methods still need to change? Are there problems you do not yet know how to solve? If you continue observing student AI use in the future, what would you most want to pay attention to?

\subsection{Additional Topics}
\noindent\textbf{Core question:} Is there anything else you consider important that we have not discussed?

% \subsection{Additional Topics}
% Is there anything else you consider important that we have not discussed?

\end{document}